\documentclass[12pt]{article}
\usepackage[T1]{fontenc}
\usepackage{amsmath,amssymb,amsthm}
\usepackage[margin=1in]{geometry}
\usepackage{hyperref}
\usepackage{color}
\usepackage[affil-it]{authblk}
\usepackage{subcaption}
\usepackage{mathrsfs} 
\usepackage{slashed} 
\usepackage{graphicx}
\usepackage{booktabs} 
\usepackage{dcolumn}
\usepackage{bm}

\usepackage{amsmath}
\usepackage{float}
\usepackage{xcolor}

\title{Intraparticle Entanglement in a free electron and underlying algebra with structure functions }

\author{P. Dasgupta \and D. Gangopadhyay }

\affil{ Department of Physics, Sister Nivedita University, DG Block , Newtown, Action Area 1, 
	
	Kolkata 700156, India }

\begin{document}

\maketitle
\begin{abstract}
     Using Dirac wavefunctions and without inducing any interactions, we show that
for the free electron (positron) there is no intraparticle entanglement for momentum $p=0$. For $p\neq 0$, momentum and spin degrees of freedom are always entangled. An analogue of the Bell- Clauser Horne Shimoney Holt correlator for intraparticle   entanglement, $\mathscr{C}(p)$, satisfies  $2\leq\mathscr{C}(p) < 2\sqrt 2$. For  $p=0$ (not entangled), $\mathscr{C}(p)= 2$.   $\mathscr{C}(p) > 2$ for $p\neq 0$ (entangled). We predict that  $\mathscr{C}(p)$ can never equal $2\sqrt 2$, i.e. there can never be maximal entanglement. 
An underlying algebra exists where structure constants are replaced by structure functions. Entanglement entropy increases with energy and  $|p|$.
\end{abstract}

\section{Introduction}
Interparticle entanglement \cite{b.1,b.2,b.3,b.4,b.5} refers to quantum correlations between two or more spatially separated particles each having  a single degree of freedom \cite{b.11b,b.12,b.14,b.15,b.20,b.22,b.23,b.24,b.30,b.31,b.42,Sudarshan1}. Here the composite wavefunction cannot be written as a direct product of the wavefunctions of the subsystems. Entanglement can also arise between two different degrees of freedom of the same particle. Here also the wavefunction of the particle cannot be written as a direct product of wavefunctions corresponding to the individual degrees of freedom. This is known as {\it intra-particle entanglement}. Non-relativistic and relativistic cases were studied in \cite{Harshman2006} and  \cite{Sudarshan,DunninghamPalgeVedral2009} respectively. Relevant literature can be found in \cite{Basu,Alm2007,BBellomo,
Yu2009,Adhikari2010,Hong2015,ArijitDutta,AlejandroFonseca,Azzini20}.
Experimental verifications have also been reported \cite{Michler2000,Almeida2008,Gadway2009,Barreiro2005,Hasegawa2003,Shen2020}. However, these experiments used external interaction potential to induce entanglement between momentum and spin of a single particle.
In this context, Zurek first explained the Stern-Gerlach experiment \cite{Stern-Ger,Pointer} arguing that the unitary evolution
suffices to establish  non-separability
although starting from an initial separable state \cite{vonNeumann}.The inhomogenous magnetic field induces entanglement between the spin and translation degrees of freedom of a single electron.This was the first example of {\it intraparticle correlations} induced by interaction with an external field. Strangely this work of Zurek is rarely cited
.In our work there will be {\it no interaction potential to induce intraparticle entanglement. The Dirac solutions \cite{Dirac28, Dirac31} for the electron (positron) are sufficient to show that intraparticle entanglement exists for $p\neq 0$ and  no entanglement for $p = 0$}.

{\it There is no non-relativistic limit for the electron and 
the Dirac wavefunctions 
$u(p,s)$ and $v(p,s)$ for electron and positron respectively show that 
the spin and momentum degrees of freedom are entangled.} This is because
$u(p,s)\neq f_{1}(p)f_{2}(s)$ and 
$v(p,s)\neq g_{1}(p)g_{2}(s)$ where $f_1,f_2,g_1,g_2$ 
are functions where the spin $s=\pm 1/2$ and momentum $p$ has continuous values. 

Plane wave solutions for positive and negative energies are $ \psi_+(x)=e^{-i\mathbf{p.x}}u(p)$ and $ \psi_-(x)=e^{i\mathbf{p.x}}v(p)$ respectively.
The positive energy spinors with momentum magnitude $p$  ( $p^2=p_x^2+p_y^2+p_z^2$) are:
\begin{equation}
\label{e_spinors}
\begin{split}
|u(p,+1/2)\rangle = N_+
\begin{pmatrix}
1 \\ 0 \\ \frac{p_z}{E_{\mathbf{p}} + m} \\ \frac{p_x + i p_y}{E_{\mathbf{p}} + m}
\end{pmatrix};
|u(p,-1/2) \rangle= N_+
\begin{pmatrix}
0 \\ 1 \\ \frac{p_x - i p_y}{E_{\mathbf{p}} + m} \\ -\frac{p_z}{E_{\mathbf{p}} + m}
\end{pmatrix}
\end{split}
\end{equation} with $N_+= \sqrt{\frac{E_{\mathbf{p}} + m}{2E_p}}$,  and $E_p=+\sqrt{p^2+m^2}$.
Negative energy spinors with momentum  $p$ are:
\begin{equation}
\label{p_spinors}
\begin{split}
|v(p, -1/2)\rangle = N_-
\begin{pmatrix}
 \frac{p_z}{E_{\mathbf{p}} - m} \\ \frac{p_x + i p_y}{E_{\mathbf{p}} - m}\\1 \\ 0 
\end{pmatrix};
|v(p, +1/2)\rangle = N_-
\begin{pmatrix}
 \frac{p_x - i p_y}{E_{\mathbf{p}} - m} \\ -\frac{p_z}{E_{\mathbf{p}} - m}\\0 \\1
\end{pmatrix}
\end{split}
\end{equation}
with $N_-=\sqrt{\frac{E_{\mathbf{p}} - m}{2E_p}}$ , $E_p=-\sqrt{p^2+m^2}$. $|u(p,\pm1/2)\rangle$ corresponds to electron having spin up and positive momentum ; or spin down and  positive momentum. $|v(p,\pm1/2)\rangle$ corresponds to positron having spin up and  negative momentum ; or spin down and  negative momentum. $E_p= \pm\sqrt{p^2+m^2}$ are the +ve and -ve energies for momentum $p$, $m$ is the electron (positron) mass. 

Consider a free electron  (positron) with spin along $z$-axis and momentum $p$ with components $p_x$, $p_y$ and $p_z$. We introduce notations. States without tilde correspond to electrons, with tilde means positrons. Electron states with $p=0$ and  $p>0$ are  $ |0_p\rangle=\begin{pmatrix}
            1\\0
        \end{pmatrix}_p$ and $|p\rangle=\begin{pmatrix}
            0\\p
        \end{pmatrix}=[p\begin{pmatrix}
            0\\1
        \end{pmatrix}]_p=p\begin{pmatrix}
            0\\1
        \end{pmatrix}_p=p|1_p\rangle$  respectively and $|1_p\rangle=\begin{pmatrix}
            0\\1
        \end{pmatrix}_p$. The up and down spins of an electron are  $|0_s\rangle=\begin{pmatrix}
            1\\0
        \end{pmatrix}_s \text{ and } |1_s\rangle=\begin{pmatrix}
            0\\1
        \end{pmatrix}_s$. Positron states with $p=0$ and $-p$ are $|\widetilde{1}_p\rangle=\widetilde{\begin{pmatrix}
            0\\1
        \end{pmatrix}_p}$ and $|-\widetilde{p}\rangle=[-p\widetilde{\begin{pmatrix}
            1\\0
        \end{pmatrix}]_p}=-p|\widetilde{1}_p\rangle$ respectively. The up spin and down spin of a positron is represented by $|\widetilde{1}_s\rangle=\widetilde{\begin{pmatrix}
            0\\1
        \end{pmatrix}_s}$ and $|\widetilde{0}_s\rangle=\widetilde{\begin{pmatrix}
 1\\0
\end{pmatrix}_s}$ respectively. Note that $p$ takes continuous values. 

In the rest frame 
($p=0$) the above Dirac spinor for electron with up and down spin is  $ |u(p=0, +1/2)\rangle =|0_p0_s\rangle $ and $|u(p=0, -1/2)\rangle = 
 |0_p1_s\rangle$ respectively. Similarly the up and down spin of positron in rest frame is represented by  $|v(p=0, -1/2)\rangle =|\widetilde{1_p}\widetilde{0_s}\rangle$ and $|v(p=0, +1/2)\rangle = 
|\widetilde{1_p}\widetilde{1_s}\rangle$ respectively. It is to be noted that we always measure spin along $z-$ axis.  Note we have used $|i_pj_s\rangle=|i_p\rangle|j_s\rangle$ for $(i,j=0,1).$

 In the rest frame there is only the spin degree of freedom and questions of intra-particle entanglement does not arise. Similar arguments hold for the positron solutions.

 Spin cannot exist in one dimension only. However, assume this wrong concept to be true just for illustration purposes. Then
{ $ |u(p_z,+1/2)\rangle=N_+\begin{pmatrix}
1 \\ 0 \\ \frac{p_z}{E_{\mathbf{p}} + m} \\ 0
\end{pmatrix}=N_+\Big[|0_p\rangle+\frac{p_z}{E_p+m}|1_p\rangle\Big]\otimes|0_s\rangle$} i.e. a direct product of two states , hence unentangled. Similar argument holds true for positron states as well.

Now a general bipartite state \textit{ in the absence of  intraparticle entanglement} has the usual expansion as
\begin{equation}
\label{usual_psi}
|\psi\rangle=\sum_{i,j=0}^1 a_{ij}|ij\rangle=a_{00}|00\rangle+a_{01}|01\rangle+a_{10}|10\rangle+a_{11}|11\rangle
\end{equation}
$a_{ij}$ are probability amplitudes with normalization \\$\sum_{i,j=0}^1a_{ij}^2=1$. There exists a matrix $A=\begin{pmatrix}
    a_{00} & a_{01}\\
    a_{10}& a_{11}
\end{pmatrix}$ such that for $DetA \neq 0$ the state $|\psi\rangle$ is entangled while 
$DetA = 0$ means the state is unentangled. Here entanglement refers to interparticle entanglement between same degrees of freedom but corresponding to two spatially separated particles. For maximally entangled bipartite qubits (Bell states) a SU(2) algebra exists under redefinition \cite{PDG}.
\section{Spin-momentum intraparticle entanglement in a single electron  and positron}
Rewrite   (\ref{e_spinors}) and (\ref{p_spinors}) as follows :
\begin{equation}
\label{e_bell}
\begin{split}
    |u(p,+1/2) \rangle= N_+ \Big(|0_p 0_s\rangle +\frac{p_z}{E_p+m}|1_p0_s\rangle+\frac{p_x + i p_y}{E_p+m}|1_p1_s\rangle \Big)\\
     | u(p,-1/2) \rangle= N_+\Big(|0_p1_s\rangle +\frac{p_x - i p_y}{E_p+m}|1_p0_s\rangle-\frac{p_z}{E_p+m}|1_p1_s\rangle\Big)
    \end{split}
\end{equation}
\begin{equation}
\label{p_bell}
\begin{split}
|v(p,-1/2)\rangle=N_- \Big(\frac{p_z}{E_p-m}|\widetilde{0_p}\widetilde{0_s}\rangle+\frac{p_x + i p_y}{E_p-m}|\widetilde{0_p}\widetilde{1_s}\rangle +|\widetilde{1_p}\widetilde{0_s}\rangle\Big)\\
|v(p, +1/2)\rangle = N_-\Big(\frac{p_x - i p_y}{E_p-m}|\widetilde{0_p}\widetilde{0_s}\rangle-\frac{p_z}{E_p-m}|\widetilde{0_p}\widetilde{1_s}\rangle +|\widetilde{1_p}\widetilde{1_s}\rangle \Big)
\end{split}
\end{equation}

 From equation (\ref{e_bell}) we note that for $|u(p,+1/2)\rangle$ {\it ,i.e,} electron with spin up  $|0_s\rangle$, a signature of down spin $|1_s\rangle$ is present in the third term. Similarly for $|u(p,-1/2)\rangle$ {\it , i.e,} electron with down spin $|1_s\rangle$, a signature of up spin $|0_s\rangle$ is present in the second term. Therefore, for $p\neq 0$ the electron wavefunction with a given spin also contains an opposite spin component which is associated with the non-zero momentum basis due to which intraparticle entanglement between spin and momentum degrees of freedom can be observed. Similar argument holds true for a positron as well and can be verified from equation (\ref{p_bell}).

  Define the matrix
$\mathscr{A}(p)=\begin{pmatrix}
    a_{00}(p) & a_{01}(p) \\
    a_{10}(p)& a_{11}(p)
\end{pmatrix}$ for an electron where $a_{ij}(p)=\langle i_p j_s|u(p,\pm1/2)\rangle$. $|u(p,+1/2)\rangle$ gives $\mathscr{A}_0$ and $|u(p,-1/2)\rangle$ gives  $\mathscr{A}_1$.
Similarly for positron states $\mathscr{A}(p)=\begin{pmatrix}
    \widetilde{a}_{00}(p)&  \widetilde{a}_{01}(p)\\
      \widetilde{a}_{10}(p)&  \widetilde{a}_{11}(p)
\end{pmatrix}$
where $\widetilde{a}_{ij}(p)=\langle \widetilde{i}_p \widetilde{j}_s|v(p,\pm1/2)\rangle$. $|v(p,-1/2)\rangle$ and  $|v(p,+1/2)\rangle$ give $\mathscr{A}_2$ and $\mathscr{A}_3$ respectively.
$\mathscr{A}_\mu(p)$ matrices $(\mu=0,1,2,3)$ are given in Table \ref{curlyA}. 
\begin{table}[H]
\centering
\footnotesize
\renewcommand{\arraystretch}{2.0}
\setlength{\tabcolsep}{5pt}
\begin{tabular}{|c|c|c|c|}
\hline
$\mathscr{A}_0(p)$ & $\mathscr{A}_1(p)$ & $\mathscr{A}_2(p)$ & $\mathscr{A}_3(p)$ \\ \hline

$N_+\begin{pmatrix}
1 & 0 \\
\dfrac{p_z}{E_p+m} & \dfrac{p_x+ip_y}{E_p+m}
\end{pmatrix}$

&

$N_+\begin{pmatrix}
0 & 1 \\
\dfrac{p_x-ip_y}{E_p+m} & -\dfrac{p_z}{E_p+m}
\end{pmatrix}$

&

$N_-
\begin{pmatrix}
\dfrac{p_z}{E_p-m} & \dfrac{p_x+ip_y}{E_p-m} \\
1 & 0
\end{pmatrix}$

&

$N_-
\begin{pmatrix}
\dfrac{p_x-ip_y}{E_p-m} & -\dfrac{p_z}{E_p-m} \\
0 & 1
\end{pmatrix}$

\\ \hline
\end{tabular}
\caption{ $\mathscr{A}_i(p)$ matrices}
\label{curlyA}
\end{table}
Note these $\mathscr{A}_\mu$ matrices are neither hermitian nor unitary.
However,  these satisfy the operator sum relation as follows. Redefining $K_\mu (p)=\frac{\mathscr{A}_\mu(p)}{\sqrt{2}}$ we get \begin{equation}
    \label{kraus}
    \sum_{\mu=0}^{3}K_\mu^\dagger(p) K_\mu(p) = \tfrac{1}{2}\sum_{\mu=0}^{3}\mathscr{A}_\mu^\dagger(p)\mathscr{A}_\mu(p) = I
\end{equation}
where we have $ N=\sqrt{\frac{|E_p|+m}{2|E_p|}};\enskip \mathscr{P}_z=\frac{p_z}{|E_p|+m};\enskip p_\perp=\frac{p_x+ip_y}{|E_p|+m}$.

 The density matrix for the electron states $|u(p,\pm1/2)\rangle$  with spin up and down along $z$-axis are :
\begin{equation}
    \label{densitym}
    \begin{split}
    \rho^{(\pm)}= |u(p,\pm1/2)\rangle \langle u(p,\pm1/2)|
    \end{split}
    \end{equation}   
The reduced density matrices are
$\rho_{(R)}^{(\pm)}=\sum_{i=0}^1 \langle i_s|\rho^{(\pm)}|i_s\rangle=\mathscr{A}_0(p)\mathscr{A}_0(p)^{\dagger}$. Similarly  $\rho_{(R)}^{(-)}=\mathscr{A}_1(p)\mathscr{A}_1(p)^{\dagger}$.
       
   The eigenvalues of the reduced density matrices (for electrons) $\rho_{(R)}^{(\pm)}$ are
\begin{equation}
    \label{eigenval}
    \begin{split}
     \lambda_{1,2}^{(\pm)}= \frac{1}{2}\left(
1 \pm \sqrt{\,1 - 4|Det \mathscr{A}_i|^{2}\,}
\right)= \frac{1}{2}\left(
1 \pm \sqrt{\frac{p_z^2+m^2}{E_p^2}}
\right)\end{split}
\end{equation}
with $|Det\mathscr{A}_i(p)|^2= \frac{p_x^2+p_y^2}{4E_p^2}$ for $(i=0,1)$.

The eigenvalues of the reduced density matrix for positrons $\widetilde{\rho^{(\pm)}}_{(R)}=\sum_{i=0}^1\langle \widetilde{i}_s|\widetilde{\rho^{\pm}}|\widetilde{i}_s\rangle$ are:
\begin{equation}
\label{lamda_p+}
\begin{split}
\widetilde{\lambda_{1,2}^{(\pm)}}= \frac{1}{2}\left(
1 \pm \sqrt{\,1 - 4|Det\mathscr{A}_k|^{2}\,}
\right)= \frac{1}{2}\left(
1 \pm \sqrt{\frac{p_z^2+m^2}{E_p^2}}
\right)
\end{split}
\end{equation}
with $|Det\mathscr{A}_k(p)|^2= \frac{p_x^2+p_y^2}{4E_p^2}$ for $(k=2,3)$.

Moving over to spherical polar co-ordinates $p_x=p\sin\theta\cos\phi,\enskip p_y=p\sin\theta\sin\phi,\enskip p_z=p\cos\theta$.
So in arbitrary non-zero momentum frame {\it ,viz,}  $p^2=p_x^2+p_y^2 +p_z^2 \neq0$ the electron states $|u(p,\pm 1/2)\rangle$ and positron states $|v(p,\pm 1/2)\rangle$ exhibits intraparticle entanglement between spin and momentum degrees of freedom since the number of eigenvalues of the reduced density matrix are two. Note that in rest frame $p^2=0$ ,we have $|Det\mathscr{A}_\mu(p)|=0$ for ($\mu=0,1,2,3$) and the reduced density matrices have only one non-zero eigenvalue  which corresponds to an unentangled state. The commutation and anti-commutation relations between $\mathscr{A}_\mu(p)$ matrices for $(\mu,\nu=0,1,2,3)$ with  $\Delta=E_p+m$ are
 
\begin{equation}
    \label{A_mu,A_nu}
    \begin{split}
[\mathscr{A}_\mu(p),\mathscr{A}_\nu(p)]=N^3\sum_\alpha f_{\mu\nu\alpha}(p,\theta,\phi)\mathscr{A}_\alpha(p)
      \\\{\mathscr{A}_\mu(p),\mathscr{A}_\nu(p)\}=N^3 \sum_\alpha d_{\mu\nu\alpha}(p,\theta,\phi)\mathscr{A}_\alpha (p)
\end{split}
\end{equation}
where of $f_{\mu\nu\alpha}(p,\theta,\phi)=-f_{\nu\mu\alpha}(p,\theta,\phi)$ and $d_{\mu\nu\alpha}(p,\theta,\phi)=d_{\nu\mu\alpha}(p,\theta,\phi)$ are functions of momentum magnitude, polar and azimuthal angles which can be found from the expanded commutation and anti-commutation relations in Eq.\ref{A_mu-comm}, Eq. \ref{A_mu_com2} and Eq. \ref{A_mu-anticomm}, Eq. \ref{A_mu_anti2} respectively.
 It can be also be shown that the $\mathscr{A}_\mu(p)$ matrices satisfies the relation 
\begin{equation}
	\label{eq:matrix-jacobi}
	[[\mathscr A_\mu,\mathscr A_\nu],\mathscr A_\rho]
	+[[\mathscr A_\nu,\mathscr A_\rho],\mathscr A_\mu]
	+[[\mathscr A_\rho,\mathscr A_\mu],\mathscr A_\nu]=0
    \end{equation}
\begin{equation}
	\label{A_mu-comm}
	\begin{split}
		[\mathscr{A}_0,\mathscr{A}_1]
		&=N^3\Bigg[
		\frac{p\cos\theta}{\Delta}
		\left(\frac{p^2}{\Delta^2}-1\right)\mathscr{A}_0
		+\left(\frac{p\sin\theta e^{i\phi}}{\Delta}-1\right)
		\left(\frac{p^2}{\Delta^2}-1\right)\mathscr{A}_1\\ &\qquad
		+2\left(\frac{p^2}{\Delta^2}
		-\frac{p\sin\theta e^{-i\phi}}{\Delta}\right)\mathscr{A}_2
		+\frac{2p\cos\theta}{\Delta}\mathscr{A}_3
		\Bigg]
		\\
		[\mathscr{A}_0,\mathscr{A}_2]
		&=N^3\Bigg[
		-\frac{p\cos\theta}{\Delta}
		\left(\frac{p^2}{\Delta^2}
		-\frac{2p\sin\theta e^{i\phi}}{\Delta}+1\right)\mathscr{A}_0
		+2\frac{p\sin\theta e^{i\phi}}{\Delta}
		\left(\frac{p\sin\theta e^{i\phi}}{\Delta}-1\right)\mathscr{A}_1\\ &\qquad
		-\left(
		\frac{p^3\sin\theta e^{i\phi}}{\Delta^3}
		+\frac{p^2}{\Delta^2}
		-\frac{p\sin\theta e^{i\phi}}{\Delta}+1
		\right)\mathscr{A}_2
		-\frac{2p^2\sin\theta\cos\theta e^{i\phi}}{\Delta^2}\mathscr{A}_3
		\Bigg]
		\\
		[\mathscr{A}_0,\mathscr{A}_3]
		&=N^3\Bigg[
		-\frac{2p^2\cos^2\theta}{\Delta^2}\mathscr{A}_0
		-\frac{p\cos\theta}{\Delta}
		\left(\frac{p^2}{\Delta^2}
		+\frac{2p\sin\theta e^{i\phi}}{\Delta}-1\right)\mathscr{A}_1\\ &\qquad
		+\frac{p\cos\theta}{\Delta}
		\left(\frac{p^2}{\Delta^2}
		-\frac{2p\sin\theta e^{-i\phi}}{\Delta}-1\right)\mathscr{A}_2
		+\frac{2p^2\cos^2\theta}{\Delta^2}\mathscr{A}_3
		\Bigg]
	\end{split}
\end{equation}
\begin{equation}
	\label{A_mu_com2}
	\begin{split}
			[\mathscr{A}_1,\mathscr{A}_2]
		&=N^3\Bigg[
		-\Big (
		\frac{p^3\sin\theta\cos^2\theta e^{-i\phi}}{\Delta^3}
		+\frac{p^2\cos^2\theta}{\Delta^2}
		+\frac{p^3\sin^3\theta e^{-i\phi}}{\Delta^3}
		-\frac{p^2\sin^2\theta}{\Delta^2}
		+\frac{p\sin\theta e^{-i\phi}}{\Delta}	\\ &\qquad-1
		\Big )\mathscr{A}_0
		-\frac{2p\cos\theta}{\Delta}
		\left(\frac{p\sin\theta e^{i\phi}}{\Delta}-1\right)\mathscr{A}_1
		-\frac{2p\cos\theta}{\Delta}
		\left(\frac{p\sin\theta e^{-i\phi}}{\Delta}+1\right)\mathscr{A}_2	\\ &\qquad
		-\left(
		\frac{p^3\sin\theta\cos^2\theta e^{i\phi}}{\Delta^3}
		-\frac{p^2\cos^2\theta}{\Delta^2}
		+\frac{p^3\sin^3\theta e^{i\phi}}{\Delta^3}
		+\frac{p^2\sin^2\theta}{\Delta^2}
		+\frac{p\sin\theta e^{i\phi}}{\Delta}+1
		\right)\mathscr{A}_3
		\Bigg],
		\\
		[\mathscr{A}_1,\mathscr{A}_3]
		&=N^3\Bigg[
		-\frac{2p^2\sin\theta\cos\theta e^{-i\phi}}{\Delta^2}\mathscr{A}_0	\\ &\qquad
		-\left(
		\frac{p^3\sin\theta\cos^2\theta e^{-i\phi}}{\Delta^3}
		-\frac{p^2\cos^2\theta}{\Delta^2}
		+\frac{p^3\sin^3\theta e^{-i\phi}}{\Delta^3}
		+\frac{p^2\sin^2\theta}{\Delta^2}
		-\frac{p\sin\theta e^{-i\phi}}{\Delta}-1
		\right)\mathscr{A}_1 \\
		&\qquad
		-2\frac{p\sin\theta e^{-i\phi}}{\Delta}
		\left(\frac{p\sin\theta e^{-i\phi}}{\Delta}+1\right)\mathscr{A}_2
		+\frac{p\cos\theta}{\Delta}
		\left(\frac{p^2}{\Delta^2}
		+\frac{2p\sin\theta e^{-i\phi}}{\Delta}+1\right)\mathscr{A}_3
		\Bigg],
		\\
		[\mathscr{A}_2,\mathscr{A}_3]
		&=N^3\Bigg[
		-\frac{2p\cos\theta}{\Delta}\mathscr{A}_0
		-2\left(\frac{p^2}{\Delta^2}
		+\frac{p\sin\theta e^{i\phi}}{\Delta}\right)\mathscr{A}_1
		+\left(\frac{p\sin\theta e^{-i\phi}}{\Delta}+1\right)
		\left(\frac{p^2}{\Delta^2}-1\right)\mathscr{A}_2 \\
		&\qquad
		-\frac{p\cos\theta}{\Delta}
		\left(\frac{p^2}{\Delta^2}-1\right)\mathscr{A}_3
		\Bigg].
	\end{split}
\end{equation}
\noindent The anti-commutation relations between $\mathscr{A}_\mu$ matrices :
\begin{equation}
	\label{A_mu-anticomm}   
	\begin{split}
		\{\mathscr{A}_0,\mathscr{A}_1\}
		&=N^3\Bigg[
		-\frac{p\cos\theta}{\Delta}
		\left(
		\frac{p^2}{\Delta^2}
		-\frac{2p\sin\theta e^{-i\phi}}{\Delta}-1
		\right)\mathscr{A}_0\\	&\qquad
		+\left(
		\frac{p^3\sin\theta\cos^2\theta e^{i\phi}}{\Delta^3}
		-\frac{p^2\cos^2\theta}{\Delta^2}
		+\frac{p^3\sin^3\theta e^{i\phi}}{\Delta^3}
		-\frac{p^2\sin^2\theta}{\Delta^2}
		+\frac{p\sin\theta e^{i\phi}}{\Delta}+1
		\right)\mathscr{A}_1\\ 	&\qquad
		-\frac{2p^2\cos^2\theta}{\Delta^2}\mathscr{A}_2
		-\frac{2p\cos\theta}{\Delta}
		\left(\frac{p\sin\theta e^{i\phi}}{\Delta}-1\right)\mathscr{A}_3
		\Bigg]
		\\
		\{\mathscr{A}_0,\mathscr{A}_2\}
		&=N^3\Bigg[
		-\frac{p\cos\theta}{\Delta}
		\left(
		\frac{p^2}{\Delta^2}+1
		\right)\mathscr{A}_0
		+\left(\frac{p\sin\theta e^{i\phi}}{\Delta}+1\right)
		\left(\frac{p^2}{\Delta^2}+1\right)\mathscr{A}_2
		\Bigg]
		\\[8pt]
		\{\mathscr{A}_0,\mathscr{A}_3\}
		&=N^3\Bigg[
		2\left(
		\frac{p^2}{\Delta^2}
		-\frac{p\sin\theta e^{-i\phi}}{\Delta}
		\right)\mathscr{A}_0
		-\frac{p\cos\theta}{\Delta}
		\left(\frac{p^2}{\Delta^2}-1\right)\mathscr{A}_1
		-\frac{p\cos\theta}{\Delta}
		\left(\frac{p^2}{\Delta^2}-1\right)\mathscr{A}_2 \\	&\qquad
		+2\left(
		\frac{p^2}{\Delta^2}
		+\frac{p\sin\theta e^{i\phi}}{\Delta}
		\right)\mathscr{A}_3
		\Bigg]
	\end{split}
\end{equation}
\begin{equation}
	\label{A_mu_anti2}
	\begin{split}
		\{\mathscr{A}_1,\mathscr{A}_2\}
		&=N^3\Bigg[
		-\left(\frac{p\sin\theta e^{-i\phi}}{\Delta}+1\right)
		\left(\frac{p^2}{\Delta^2}-1\right)\mathscr{A}_0
		-\frac{2p\cos\theta}{\Delta}\mathscr{A}_1
		-\frac{2p\cos\theta}{\Delta}\mathscr{A}_2\\	&\qquad
		+\left(\frac{p\sin\theta e^{i\phi}}{\Delta}-1\right)
		\left(\frac{p^2}{\Delta^2}-1\right)\mathscr{A}_3
		\Bigg]
		\\\\
		\{\mathscr{A}_1,\mathscr{A}_3\}
		&=N^3\Bigg[
		-\left(\frac{p\sin\theta e^{-i\phi}}{\Delta}-1\right)
		\left(\frac{p^2}{\Delta^2}+1\right)\mathscr{A}_1
		-\frac{p\cos\theta}{\Delta}
		\left(\frac{p^2}{\Delta^2}+1\right)\mathscr{A}_3
		\Bigg],
		\\[8pt]
		\{\mathscr{A}_2,\mathscr{A}_3\}
		&=N^3\Bigg[
		\frac{2p\cos\theta}{\Delta}
		\left(\frac{p\sin\theta e^{-i\phi}}{\Delta}+1\right)\mathscr{A}_0
		-\frac{2p^2\cos^2\theta}{\Delta^2}\mathscr{A}_1\\&\qquad
		-\left(
		\frac{p^3\sin\theta\cos^2\theta e^{-i\phi}}{\Delta^3}
		+\frac{p^2\cos^2\theta}{\Delta^2}
		+\frac{p^3\sin^3\theta e^{-i\phi}}{\Delta^3}
		-\frac{p^2\sin^2\theta}{\Delta^2}
		+\frac{p\sin\theta e^{-i\phi}}{\Delta}-1
		\right)\mathscr{A}_2 \\
		&\qquad
		-\frac{p\cos\theta}{\Delta}
		\left(
		\frac{p^2}{\Delta^2}
		+\frac{2p\sin\theta e^{i\phi}}{\Delta}-1
		\right)\mathscr{A}_3
		\Bigg]
	\end{split}
\end{equation}
\section{Analogue of B-CHSH (Bell-Clauser Horne Shimoney Holt) Correlator for the Positive-Energy Dirac Spinor}
 As per Dirac theory,
the spin operator is $S$, $\gamma_{\mu}, \gamma_{5}$ are the Dirac matrices  and $\slashed{S}=\gamma_\mu S^\mu$, $(\mu=0,1,2,3)$. We have  $\gamma_5\slashed{S}=\begin{pmatrix}
    \mathbf{S}.\mathbf{\sigma} & 0 \\0 &-\mathbf{S}.\mathbf{\sigma}
\end{pmatrix}$ where  $\mathbf{S}.\mathbf{\sigma}=\sum_{i=1}^3 S_i\sigma_i$. 
 The relativistic momentum operator is $p^\mu=-i\hbar \partial^\mu$ and $\slashed{p}=\gamma_\mu p^\mu$. An analogue of B-CHSH correlator then is\cite{b.3,b.5},
\begin{equation}
\label{C(p)}
\begin{split}
\mathscr {C}(p,\theta)
=
E(\mathbf a,\mathbf b)
+E(\mathbf a,\mathbf b')
+E(\mathbf a',\mathbf b)
-E(\mathbf a',\mathbf b') 
\\=
2\sqrt{
1+\frac{p_x^2+p_y^2}{E_p^2}
}=2\sqrt{
1+\frac{p^2\sin^2\theta}{E_p^2}
}=2\sqrt{1+4|Det\mathscr{A}_0|^2}
\end{split}
\end{equation}
where $ E(\mathbf a,\mathbf b)=\sum_{i,j}a_i\langle u |\sigma_i \otimes \sigma_j|u\rangle b_j=\sum_{i,j}a_i =\frac{p_x}{E_p}(a_x b_x - a_y b_y)
 + \frac{p_y}{E_p}(a_x b_y + a_y b_x) 
 + \frac{p_z}{E_p}(a_x b_z + a_z b_x)
 - \frac{p_y}{E_p}(a_y b_x - a_x b_y)
 + a_z b_z 
$. axes $\mathbf a=(\cos\phi,\sin\phi,0),\enskip\mathbf a'=(-\sin\phi,\cos\phi,0)$, $  \mathbf b=\tfrac{1}{\sqrt2}(\cos\phi-\sin\phi,\sin\phi+\cos\phi,0),\enskip \mathbf b'=\tfrac{1}{\sqrt2}(\cos\phi+\sin\phi,\sin\phi-\cos\phi,0)$ where $ \tan\phi=\frac{p_y}{p_x}$.

\begin{figure}[H]
    \centering
    \centering
    \begin{subfigure}{0.40\textwidth}
        \centering
        \includegraphics[width=\linewidth]{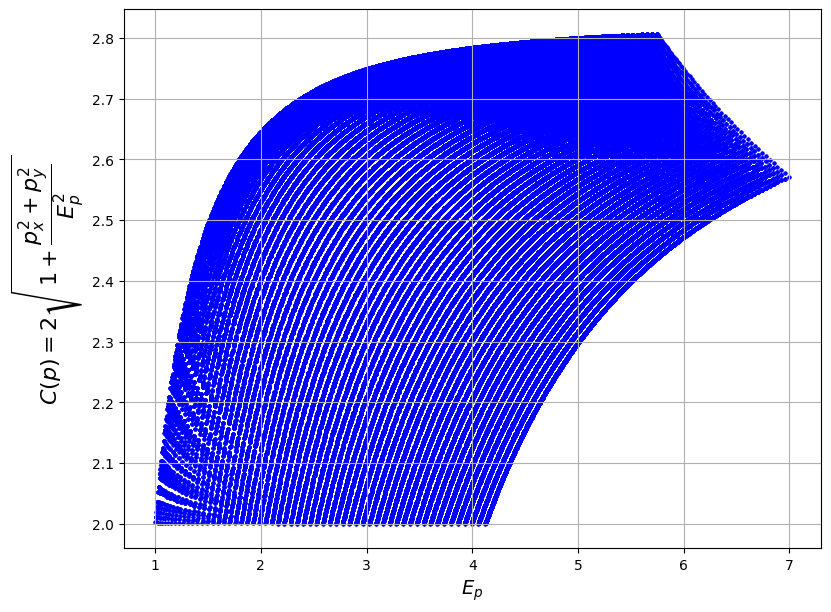}
        \caption{$\mathscr{C}(p)$ vs $E_p$ }
        \label{Chsh_fig}
    \end{subfigure}\hfill
    \begin{subfigure}{0.40\textwidth}
        \centering
        \includegraphics[width=\linewidth]{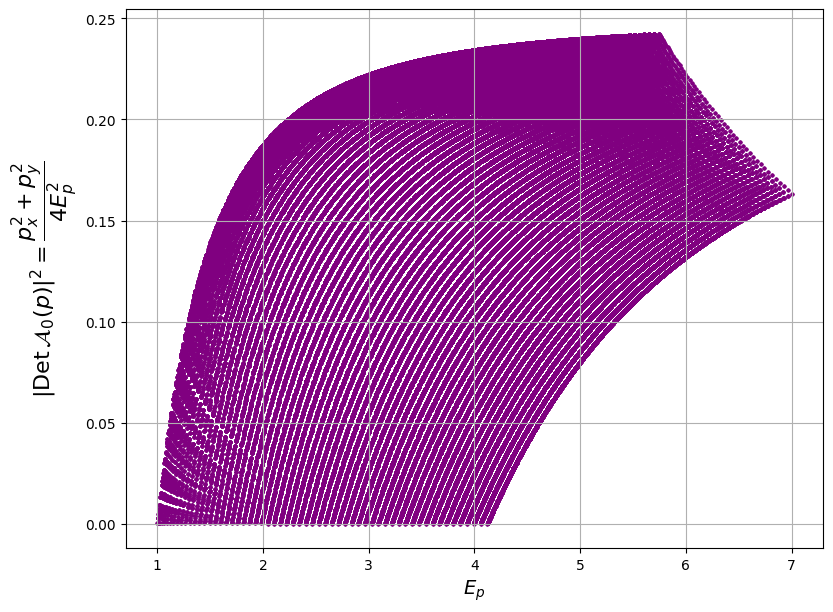}
        \caption{ $|Det\mathscr{A}_0(p)|^2$ vs $E_p$}
        \label{Det_fig}
    \end{subfigure}
     \begin{subfigure}{0.35\textwidth}
        \centering
        \includegraphics[width=\linewidth]{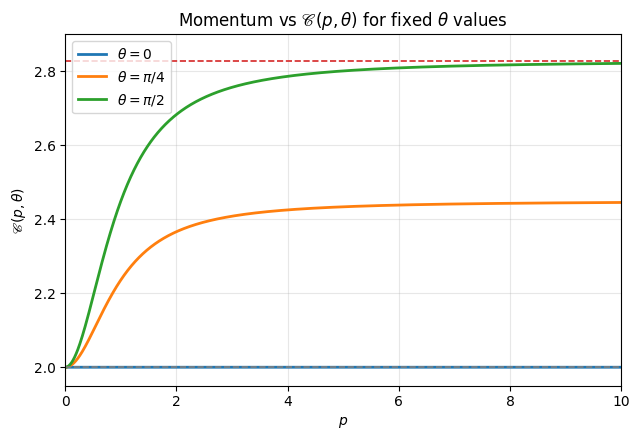}
        \caption{  $\mathscr{C}(p,\theta)$ vs $p$ for fixed $\theta=0,\pi/4,\pi/2$ }
        \label{c(p)v p}
    \end{subfigure} 
     \begin{subfigure}{0.35\textwidth}
        \centering
        \includegraphics[width=\linewidth]{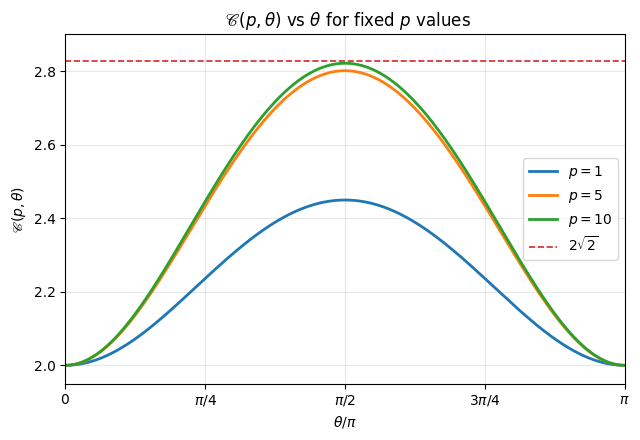}
        \caption{  $\mathscr{C}(p,\theta)$ vs $\theta$ for fixed $p=1,5,10$ }
        \label{c(p)v theta}
    \end{subfigure}
    \caption{Plot of $\mathscr{C}(p)$ and $|Det\mathscr{A}_0|^2$ corresponding to $|u(p,+1/2)\rangle$ and $m=1$}
    \label{Chsh_det}
\end{figure}

Note that for $p=0$ {\t,viz,} $p_z=p_y=p_z=0$ the B-CHSH analogue $\mathscr{C}(p)=2$ and there is  no intraparticle entanglement. For $p>0$ there is intraparticle entanglement. 
However, the spin and the momentum can never be maximally entangled as seen in Fig. \ref{Chsh_det}. This is understood as follows:  Maximal entanglement means $\mathscr{C}(p)=2\sqrt{2}$ which on simplification gives $ p_z^2+m^2 =0$
which is an absurdity for both $p_z=0$ and $p_z \neq 0$.
On plotting the variation of correlator $\mathscr{C}(p)$ and $|Det\mathscr{A}_0|^2$ with energy $E_p$  we get Fig. \ref{Chsh_det}.
In contradistinction, maximal interparticle entanglement between spin degrees of freedom gives the usual B-CHSH \cite{b.5} correlator $C=2\sqrt{2}$ .

Further, for fixed momentum magnitude $p=p_{fix}$ $\mathscr{C}(p_{fix})$ increases as $\theta \to \pi/2$. For $\theta=2n\pi$ where $n= 0,1,2..$ the value of $\mathscr{C}(p_{fix})=2$ , so there is no intra-particle entanglement as the momentum is only along the z-direction. This fact was already demonstrated in the paragraph just above equation (\ref{usual_psi}). This is also shown in Fig. \ref{c(p)v theta}
 In case of interparticle entanglement between spin degree of freedom of two spatially separated particles if we know the polarization axis of the spin for the first particle then for fixed concurrence the entire Bloch sphere is not available for the spin of the other particle. The accessible region for spin of the second particle are concentric sphere whose radius decreases as concurrence increases  \cite{Sudarshan1}. 
Moreover we can also get back the same physical interpretation using the determinant route. It was shown in \cite{PDG} that for the state $|\psi\rangle$ given in equation (\ref{usual_psi}) the reduced density matrix $\rho_B=\langle 0_A|\rho|0_A\rangle+\langle 1_A|\rho|1_A\rangle$ for the subsystem $B$ when we measure subsystem $A$ along $z-$ axis is 
\begin{equation}
\begin{split}
    \rho_B=A^{\dagger}A=\frac{1}{2}(I+r_i\sigma_i)\\
     Det\rho_B=|DetA|^2
= \frac{1}{4}\left[1 - (r_1^2 + r_2^2 + r_3^2)\right]
\end{split}
\end{equation}
 where $A$ matrix is given immediately after equation (\ref{usual_psi}) and $\rho=|\psi\rangle\langle \psi|$ is the density matrix for the state $|\psi\rangle$
in Bloch vector notation \cite{ekert_qubit_guide} 
where $\sigma_i$'s are Pauli matrices and $\mathbf{r}=r_1 \widehat{x}+r_2 \widehat{y}+r_3 \widehat{z}$.

\begin{figure}[H]
    \centering
    \begin{subfigure}[t]{0.35\textwidth}
        \centering
        \includegraphics[width=\linewidth]{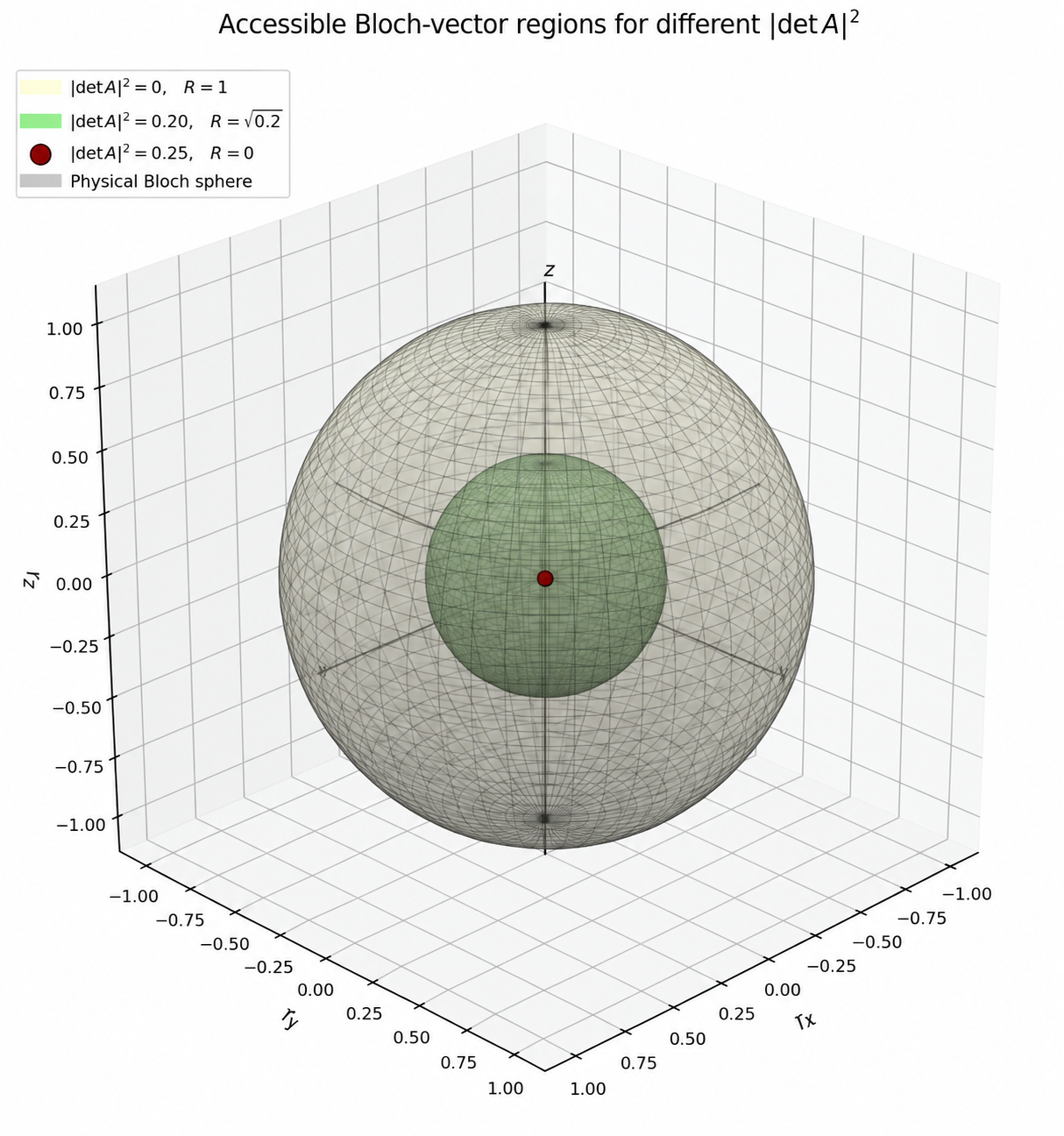}
        \caption{Available region of Bloch Sphere for spin of second particle for various values of $|DetA|^2$}
        \label{inter_fig}
    \end{subfigure}%
    \hfill
    \begin{subfigure}[t]{0.50\textwidth}
        \centering
        \includegraphics[width=\linewidth]{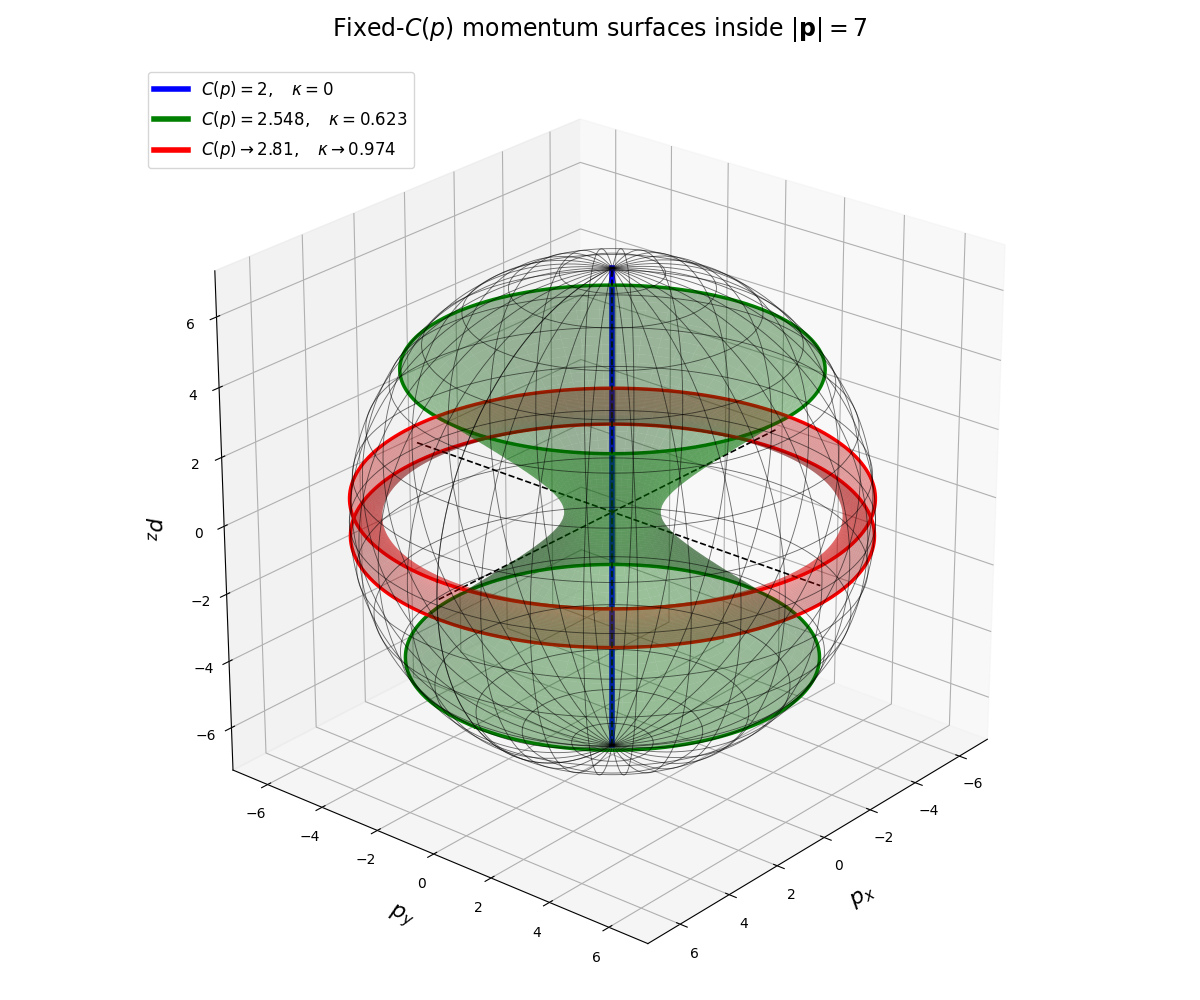}
        \caption{Available region of momentum space for given value of $\mathscr{C}_{fix}(p)$ when spin is always measured along $z-$ axis}
        \label{Mom-sur}
    \end{subfigure}
    \caption{Available regions of Bloch sphere and Momentum space for interparticle and intraparticle entanglement respectively.}
    \label{Intra v Inter}
\end{figure}

So the accessible regions for the second particle is a sphere of radius $r=\sqrt{1-4|DetA|^2}$ for fixed value of $|DetA|$ which reduces with increase in the value of $DetA$. For maximally entangled state $|DetA|^2=\frac{1}{4}$. So $r=0$ {\it ,viz,} the center of the Bloch sphere marks a maximally entangled state.
The available regions are given in Fig. \ref{inter_fig}. 
In Ref. \cite{Sudarshan} it was shown that for any two fixed momentum vectors given a fixed value of concurrence between spin and momentum degrees of a spin-$\frac{1}{2}$ particle the entire Bloch sphere is not available for the spin qubit and it is reduced. {\it  The available region is restricted to an ellipsoid inside the Bloch sphere}.
For any given fixed value $\mathscr{C}_{fix}(p)$ we get the hyperboloid given by equation (\ref{mom-surfae})
\begin{equation}
    \label{mom-surfae}
    \begin{split}
        \frac{p_x^2+p_y^2}{\frac{m^2\kappa}{(1-\kappa)}}-\frac{p_z^2}{m^2}=1
    \end{split}
\end{equation}
with $\kappa= \frac{  \mathscr{C}_{fix}^2(p)}{4}-1$ ; and  $ \kappa(p_x^2+p_y^2+p_z^2+m^2)=p_x^2+p_y^2$ and
$\mathscr{C}2\leq \mathscr{C}_{fix}(p) <2\sqrt{2} \enskip(\approx 2.828)$. Accordingly $0\leq \kappa <1$.
 The result of equation (\ref{mom-surfae}) is a hyperboloid surface. The physical interpretation is that for any fixed $\mathscr{C}_{fix}(p)$ when the spin polarization is along the z-axis,  only those momentums vectors $p$ are possible whose components satisfies equation (\ref{mom-surfae}). The allowed region is given in Fig. \ref{Mom-sur}.
 Note that we start from Dirac solutions and not from some $|\psi(p,W(s))\rangle$ under a unitary Lorentz transformation and Wigner rotation of spin $W(s)$ \cite{Sudarshan}. We do not have any analogue of any  Bloch-like sphere with respect to momentum.

\section{Entanglement Entropy}
  $S(p)=-\lambda_i(p)ln\Big(\lambda_i(p)\Big)$ is a measure of the intra-particle entanglement where $\lambda_i(p)$ are the eigenvalues of the reduced density matrix of the spin degree of freedom for each of the spinors. There are two reduced density matrices for electrons whose eigenvalues are Eq. (\ref{eigenval}) and two reduced density matrices for positrons whose eigenvalues are in Eq. (\ref{lamda_p+}). $S(p)=0$ for intra-particle un-entanglement and $S(p)=ln2$ for intra-particle maximal entanglement. However maximal entanglement is never achieved in intra-particle entanglement.
 
 So accordingly the entanglement entropy of the state $|u(p,\pm1/2)\rangle$ is 
\begin{equation}
\label{S-p}
\begin{split}
    S_{E_p>0}(p)=-\lambda_1^\pm ln(\lambda_1^\pm)-\lambda_2^\pm ln(\lambda_2^\pm)
  \\  =-[ \frac{1}{2}\left(
1 + \sqrt{\frac{p_z^2+m^2}{E_p^2}}
\right)]ln[ \frac{1}{2}\left(
1 + \sqrt{\frac{p_z^2+m^2}{E_p^2}}
\right)]  \\ - [ \frac{1}{2}\left(
1 - \sqrt{\frac{p_z^2+m^2}{E_p^2}}
\right)]ln [ \frac{1}{2}\left(
1 - \sqrt{\frac{p_z^2+m^2}{E_p^2}}
\right)]
    \end{split}
\end{equation}
Similarly for the negative energy solutions corresponding to a positron we have 
\begin{equation}
\label{S-pos}
    S_{E_p<0}(p)=-\widetilde{\lambda_1^\pm }ln(\widetilde{\lambda_1^\pm})-\widetilde{\lambda_2^\pm }ln(\widetilde{\lambda_2^\pm})
\end{equation}
 where $\widetilde{\lambda_1^\pm}$ and $\widetilde{\lambda_2^\pm}$ are the eigenvalues of the reduced density matrix corresponding to the positron states $|v(p,\pm1/2)\rangle$ given in equation (\ref{lamda_p+})
 It was shown in \cite{PDG} that the interparticle entanglement entropy varies as a one dimensional curve as the $|DetA|$ increases between spin degrees of freedom of two spatially separated electrons described by the state $|\psi\rangle$ (equation \ref{usual_psi}). $S_\psi$ in terms of $|DetA|^2$ is :
\begin{equation}
	\label{entropy-psi}
	\begin{split}
		S_{\psi}= 
        -(1/2)(1- \sqrt{(1-4|DetA|^2})ln\Big((1/2)\\(1-\sqrt{(1-4|DetA|^2})\Big)\\ 
        -(1/2)(1+\sqrt{(1-4|DetA|^2)}ln\Big((1/2)\\(1+ \sqrt{(1-4|DetA|^2)}\Big)
	\end{split}
\end{equation}

\begin{figure}[H]
    \centering
    \begin{subfigure}{0.25\textwidth}
        \centering
        \includegraphics[width=\linewidth]{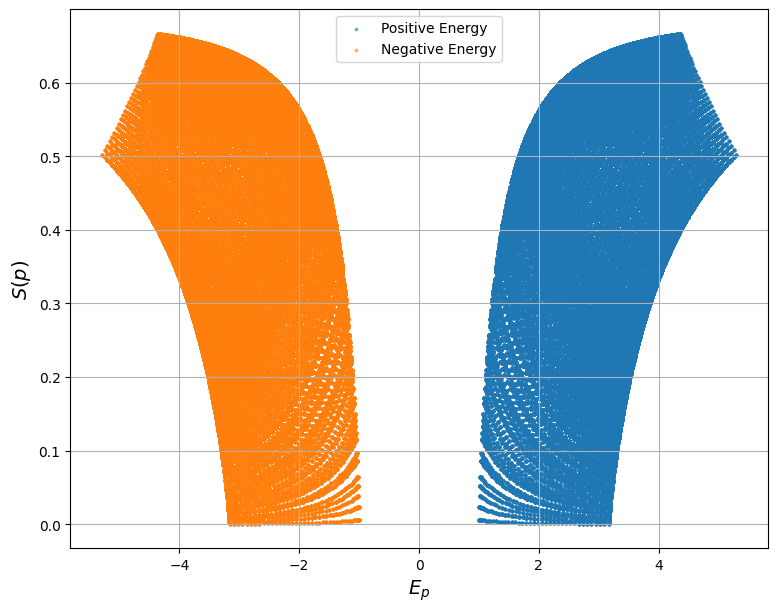}
        \caption{$S(p)$ vs $E_p$}
        \label{fig:sub1}
    \end{subfigure}
    \hfill
    \begin{subfigure}{0.25\textwidth}
        \centering
        \includegraphics[width=\linewidth]{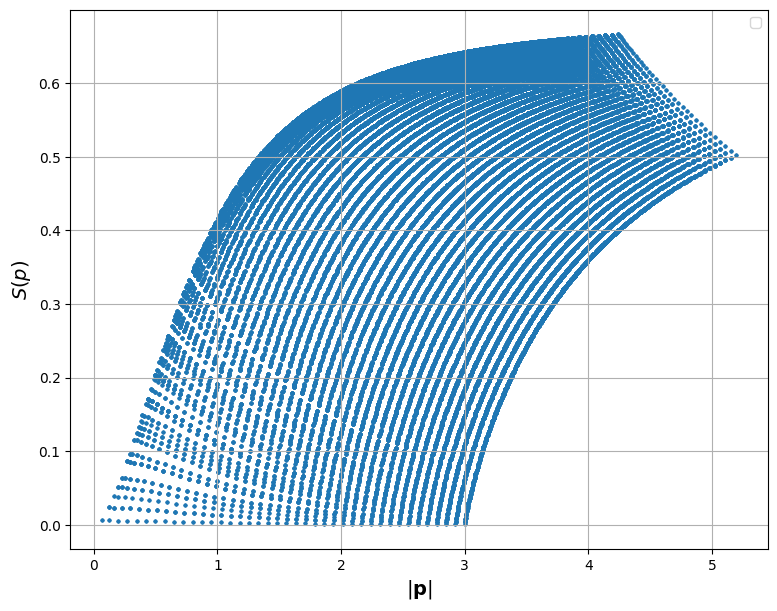}
        \caption{$S(p)$ vs $|p|$}
        \label{fig:sub2}
        \end{subfigure}
         \hfill
           \begin{subfigure}{0.30\textwidth}
        \centering
        \includegraphics[width=\linewidth]{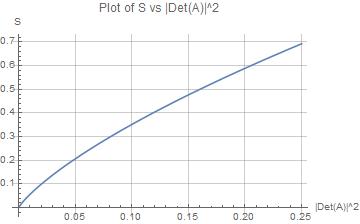}
        \caption{$S_\psi$ vs $|DetA|^2$ for $|\psi\rangle$}
        \label{s vs d fig}
        \end{subfigure}
  
    \caption{Intraparticle entanglement entropy $S(p)$ and interparticle entanglement entropy $S_\psi$}
    \label{fig:Entropy}
\end{figure}

$S_\psi$ versus $|DetA|^2$ for the state $|\psi\rangle$ is given in Fig. \ref{s vs d fig}.

 Intra-particle entanglement entropy $S(p)$ as a function of energy $E_p$ and absolute value of the momentum $|p|$ (taking the electron mass $m=1$ in natural units) is in Fig. \ref{fig:sub1} and Fig. \ref{fig:sub2} respectively.

It is readily in Fig. \ref{fig:sub1} and Fig. \ref{fig:sub2} that the intra-particle entanglement entropy $S(p)$  for a single electron (or positron) has a spread. This is due to the fact  that $S(p)$ depends on the determinant $\mathscr{A}_\mu(p)$ (equation \ref{eigenval},\ref{lamda_p+},\ref{S-p},\ref{S-pos}) and $|Det\mathscr{A}_\mu|^2=\frac{p_x^2+p_y^2}{E_p^2}$. Thus when $S(p)$ is plotted against energy $E_p$ or magnitude of momentum $|p|^2=p_x^2+p_y^2+p_z^2$ the same value of energy and magnitude of momentum can appear for various combinations of the momentum components $p_x$,$p_y$ and $p_z$. Moreover for various combination of momentum components even for a fixed $E_p$ and $p$ the square of determinant of $\mathscr{A}_\mu$ can take multiple values which is clearly visible from the plot between $|Det \mathscr{A}_0|^2$ vs $E_p$ given in Fig. \ref{Det_fig} which also has a spread.

The spreaded nature of the variation entanglement entropy $S(p)$  with energy or magnitude of momentum in case of intraparticle entanglement between momentum and spin degrees of freedom of a single electron (or positron) and the helps us distinguish between the phenomenon of intraparticle and interparticle entanglement.

\section{Conclusion:}
The principal findings of this work are:

(a)There is no {\it intraparticle entanglement} for momentum $p=0$ in free  electrons and positrons. But for  $p\neq 0$, momentum and spin degrees of freedom are always entangled. Entanglement is in-built in the Dirac solutions and we do not use interactions to induce intraparticle entanglement.

(b) We construct an analogue of the Bell- Clauser Horne Shimoney Holt (B-CHSH) correlator $\mathscr{C}(p)$ for intraparticle entanglement and $\mathscr{C}(p) =2$ for $p= 0$ (unentangled) and$\mathscr{C}(p) > 2$ for $p\neq 0$ (entangled).

(c)We predict that  there is no maximal intraparticle entanglement in free electrons and positrons as $\mathscr{C}(p) < 2\sqrt{2}$ i.e. always less than the value for maximal entanglement. 

(d) There exists an underlying algebra where structure constants are replaced by structure functions.

(e) Entanglement entropy increases with energy and  $|p|$. There is a spread in intraparticle entropy for a given value of momentum , whereas there is no such spread 
in case of interparticle entanglement between the spin degrees of freedom of two spatially separated electrons. This is because there is now entanglement between discrete (spin) and continuous (momentum) degrees of freedom which is evident from the plot of entanglement entropy and relevant parameters. This is another distinguishing feature between intraparticle and interparticle entanglement.
\section{Acknowledgement}
One of the author(PDG) would like to thank Sister Nivedita University for providing research scholarship, under Student ID-2331207003001


\end{document}